\documentclass[aps,prd,twocolumn,10pt,nofootinbib,floatfix]{revtex4-2}
\usepackage[T1]{fontenc}
\usepackage{lmodern}
\usepackage{amsmath,amssymb,bm,graphicx,booktabs,xcolor}
\usepackage{amsthm}
\newtheorem{proposition}{Proposition}
\usepackage[colorlinks=true,linkcolor=blue!60!black,citecolor=blue!60!black,urlcolor=blue!60!black]{hyperref}
\newcommand{\dd}{\mathrm{d}}
\newcommand{\KE}{K_E}
\newcommand{\KL}{K_L}
\newcommand{\KP}{K_P}
\begin{document}
\title{Viscous and Ohmic dissipation, heat conduction and magnetic induction in relativistic helical shear flows: A Taylor--Couette problem motivated by jet shear layers}
\author{Ani Gelekva}
\email{aghel22@freeuni.edu.ge}
\affiliation{School of Physics, Free University of Tbilisi, Tbilisi 0183, Georgia}
\affiliation{Ilia State University, Tbilisi 0162, Georgia}
\date{\today}
\begin{abstract}
The special-relativistic Taylor--Couette problem with radial heat conduction is extended to helical flow, in which a viscous fluid between two coaxial interfaces both rotates and moves along the axis, as in an idealized shear layer between the spine and the sheath of a relativistic jet. In the Eckart frame, three Killing vectors give constant radial fluxes of energy, angular momentum and axial momentum, and elimination of the heat flux leaves velocity equations with a single power of the total Lorentz factor. The viscous heating contains a mixed term in the two shear rates. For axial shear with equal interface temperatures the problem is solved in closed form. In a fiducial case the angular-momentum flux is $2.63$ times its classical value, mostly through time dilation of the laboratory-frame rotation, and the dissipated mechanical power exceeds the sum of the separate rotational and axial values by $32\%$. If the fluid is an electrical conductor in an external magnetic field and the axial electric field vanishes, only a radial field component couples to the flow. It brakes the axial motion and, in a layer without net axial current, redistributes angular momentum without exerting a net torque. Magnetic induction leaves the nonrelativistic solution unchanged and alters the forces at order $v^2/c^2$.
\end{abstract}
\maketitle

\section{Introduction}
Relativistic jets from active galactic nuclei and other compact objects are often described as transversely structured outflows, in which a fast inner spine is surrounded by a slower sheath \cite{Ghisellini2005}. If the jet also rotates, the layer between the two regions is sheared both in the azimuthal and in the longitudinal direction. Such velocity shear has been considered as a site of particle acceleration, with longitudinal and rotational shear treated as separate mechanisms \cite{RiegerDuffy2004}. Rotating relativistic jets have also been examined extensively with respect to their stability. A relativistic form of the Rayleigh criterion for centrifugal instability was derived for jets in Ref.~\cite{GourgouliatosKomissarov2018}, and its suppression by an axial magnetic field was studied in Ref.~\cite{Komissarov2019}. The linear stability of rotating magnetized relativistic jets \cite{Bodo2019} and the current-driven instability of rotating jets \cite{Mizuno2012} have been investigated, and a general methodology for the linear stability of cylindrical relativistic MHD jets is available \cite{Vlahakis2023}. The base flows of these studies, however, are ideal; for example, the model of Ref.~\cite{Bodo2019} is cold and perfectly conducting. The structure of a stationary viscous, heat-conducting shear layer, in which the dissipated energy must be carried away, is a different question.

In the special-relativistic Taylor--Couette problem \cite{Paper1}, viscous heating in a stationary rotating flow cannot be balanced without a radial heat flux, and that heat flux, because heat carries momentum in the Eckart frame, enters the angular-momentum balance and modifies the velocity profile. The same property, termed the inertia of heat, was established for planar Couette flows in Ref.~\cite{Gavassino2026}, whose analysis also showed that a stationary state requires the excess energy to leave through the boundaries. A first analysis of planar Couette flow with heat exchange at the plates, in Eckart's first-order theory, was given in Ref.~\cite{GranikChapline1996}; the planar Couette and Poiseuille solutions of Ref.~\cite{Rogava1996} did not include the heat flux. In all these cases the flow has a single shear rate. The classical counterpart with both rotation and axial sliding, spiral Couette flow, is well studied \cite{MeseguerMarques2000,Bocchi2026}. To the author's knowledge, however, the relativistic helical problem with heat conduction has not been treated, and neither has its magnetized counterpart with finite electrical conductivity.

The present paper extends the formulation of Ref.~\cite{Paper1} to such a helical flow. The additional axial velocity introduces a third Killing vector, $\partial_z$, and therefore a third conserved flux, of longitudinal momentum. The questions examined are how longitudinal relativistic motion modifies the angular-velocity profile, how rotation modifies the longitudinal momentum transport, how the inertia of heat couples the three fluxes, and under which thermal boundary conditions the velocities are independent of the thermal conductivity. The paper is in two parts. Part I (Secs.~\ref{sec:classical}--\ref{sec:results}) treats the hydrodynamic problem. Part II adds a magnetic field produced by sources outside the layer, first as an imposed field (Sec.~\ref{sec:mhdA}) and then with the field induced by the currents in the layer (Sec.~\ref{sec:mhdB}). The stability of the base flow is not treated, although the fiducial flow is expected to be unstable at large Reynolds number (Sec.~\ref{sec:results}). Relative to Ref.~\cite{Paper1}, the new results are the third flux and its coupling to the other two; the mixed heating term and its bounds (Proposition~\ref{prop:pos}); the exact solution for axial shear (Proposition~\ref{prop:axial}); the covariance under axial boosts and its use to separate kinematic from dynamical effects; and, in Part II, the conditions under which a magnetic field couples to the helical flow and the role of the external circuit (Propositions~\ref{prop:torque}--\ref{prop:induction}).

The metric signature is $(-,+,+,+)$ and $c=1$, except where it is restored. $T$ denotes the temperature, $T^{\mu\nu}$ the stress-energy tensor, and primes radial derivatives.

\section{Classical helical Couette flow}
\label{sec:classical}
An incompressible Newtonian fluid of dynamic viscosity $\eta$ between coaxial cylinders of radii $R_1<R_2$, rotating with angular velocities $\Omega_1,\Omega_2$ and sliding axially with velocities $V_1,V_2$, has the stationary laminar solution
\begin{equation}
\Omega_{\rm cl}=a_1+\frac{a_2}{r^2},\qquad V_{\rm cl}=c_1+c_2\ln r,
\label{classical}
\end{equation}
with constants fixed by the four wall velocities. The two components decouple: the azimuthal and axial momentum fluxes per unit length, divided by $2\pi$, are $K_{L,\rm cl}=2\eta a_2$ and $K_{P,\rm cl}=-\eta c_2$, and the viscous heating rate $\eta[(r\Omega')^2+(V')^2]$ is the sum of two independent contributions. Both properties are lost in the relativistic problem.

\section{Relativistic kinematics}
\label{sec:kinematics}
\subsection{Four-velocity and four-acceleration}
In cylindrical coordinates the Minkowski metric is
\begin{equation}
\dd s^2=-\dd t^2+\dd r^2+r^2\dd\phi^2+\dd z^2 .
\end{equation}
The flow is assumed to be stationary, axisymmetric and invariant along the axis, $\partial_t=\partial_\phi=\partial_z=0$, and to have no radial velocity. The four-velocity is
\begin{equation}
U^\mu=\gamma(1,0,\Omega,V),\qquad \gamma=\left(1-r^2\Omega^2-V^2\right)^{-1/2},
\label{U}
\end{equation}
with $\Omega(r)$ the angular velocity and $V(r)$ the axial velocity. The azimuthal velocity is $v_\phi=r\Omega$, and the timelike condition is $v_\phi^2+V^2<1$. Because $U^r=0$ and nothing depends on $t,\phi,z$, the expansion vanishes, $\theta=\nabla_\mu U^\mu=0$. The only nonzero component of the four-acceleration is
\begin{equation}
a^r=-\gamma^2r\Omega^2 .
\label{acc}
\end{equation}
The axial motion does not contribute to the acceleration, because the $z$ direction is not curved; it enters only through $\gamma$.

\subsection{Shear tensor and viscous heating}
For zero bulk viscosity the shear tensor is $\sigma^{\mu\nu}=\nabla^{(\mu}U^{\nu)}+U^{(\mu}a^{\nu)}-\tfrac13\theta h^{\mu\nu}$, with $h^{\mu\nu}=g^{\mu\nu}+U^\mu U^\nu$. Its radial components are (Appendix~\ref{app:proofs})
\begin{align}
\sigma^{rt}&=\tfrac12\gamma^3\left(r^2\Omega\Omega'+VV'\right),\label{srt}\\
\sigma^{r\phi}&=\tfrac12\gamma^3\left[(1-V^2)\Omega'+\Omega VV'\right],\label{srphi}\\
\sigma^{rz}&=\tfrac12\gamma^3\left[(1-r^2\Omega^2)V'+r^2\Omega V\Omega'\right],\label{srz}
\end{align}
and $\sigma^{rr}=0$. For $V=0$, Eq.~\eqref{srphi} reduces to the cubic factor $\gamma^3\Omega'/2$ of Ref.~\cite{Paper1}. The invariant heating rate $\Phi=2\eta\sigma_{\mu\nu}\sigma^{\mu\nu}$ is
\begin{align}
\Phi&=\eta\gamma^4\left[(1-V^2)r^2\Omega'^2+(1-r^2\Omega^2)V'^2+2r^2\Omega V\Omega'V'\right]\nonumber\\
&=\eta\gamma^4\left[(r\Omega')^2+V'^2-(V\,r\Omega'-v_\phi V')^2\right].
\label{Phi}
\end{align}
The mixed term couples the two shear rates. Its sign depends on the relative orientation of the velocity and of its radial derivative, so that rotational and longitudinal shear do not contribute independently.

\begin{proposition}[Positivity]\label{prop:pos}
Let $S=(r\Omega')^2+V'^2$. For $v_\phi^2+V^2<1$ and $\eta>0$, $\eta\gamma^2S\le\Phi\le\eta\gamma^4S$. The lower bound is attained when the gradient $(r\Omega',V')$ is orthogonal to the velocity $(v_\phi,V)$, and the upper bound when it is parallel to it.
\end{proposition}
\begin{proof}
The subtracted term in Eq.~\eqref{Phi} is the square of the scalar product of $(r\Omega',V')$ with $(V,-v_\phi)$, a vector orthogonal to $(v_\phi,V)$. It is therefore nonnegative and, by the Cauchy--Schwarz inequality, at most $(v_\phi^2+V^2)S$, with equality for a gradient orthogonal to $(v_\phi,V)$. The bracket thus lies between $(1-v_\phi^2-V^2)S=\gamma^{-2}S$ and $S$.
\end{proof}
Shear of the speed is thus weighted by $\gamma^4$ and shear of the direction of motion by $\gamma^2$. Consequently $\Phi$ vanishes only for rigid helical motion, $\Omega'=V'=0$, which is a Killing flow ($U^\mu\propto\partial_t+\Omega\partial_\phi+V\partial_z$).

\section{Conservation laws and heat transport}
\label{sec:conservation}
\subsection{Three Killing fluxes}
In the Eckart frame, in which $U^\mu$ is defined by the particle-number current $N^\mu=nU^\mu$, the stress-energy tensor is
\begin{equation}
T^{\mu\nu}=(e+P)U^\mu U^\nu+Pg^{\mu\nu}-2\eta\sigma^{\mu\nu}+q^\mu U^\nu+q^\nu U^\mu,
\label{Tmunu}
\end{equation}
with $e$ the comoving energy density, $P$ the pressure, and the heat flux $q^\mu=(0,q,0,0)$, which is orthogonal to $U^\mu$ since $U^r=0$. The Eckart law \cite{Eckart1940} with Eq.~\eqref{acc} gives
\begin{equation}
q=-\kappa\left(T'-T\gamma^2r\Omega^2\right).
\label{eckart}
\end{equation}
For each of the Killing vectors $\partial_t,\partial_\phi,\partial_z$, the component $\nabla_\mu T^\mu{}_\nu=0$ reduces to $(rT^r{}_\nu)'=0$. The constants
\begin{equation}
\KE=-rT^r{}_t,\qquad \KL=rT^r{}_\phi,\qquad \KP=rT^r{}_z
\label{fluxes}
\end{equation}
are the outward radial fluxes of energy, angular momentum and longitudinal momentum per unit length, divided by $2\pi$. For $V=0$, $\KE$ and $\KL$ coincide with the constants of Ref.~\cite{Paper1}, $rT^{rt}$ and $r^3T^{r\phi}$. Explicitly,
\begin{equation}
\begin{aligned}
\KE&=r(-2\eta\sigma^{rt}+\gamma q),\\
\KL&=r^3(-2\eta\sigma^{r\phi}+\gamma\Omega q),\\
\KP&=r(-2\eta\sigma^{rz}+\gamma Vq).
\end{aligned}
\label{fluxes2}
\end{equation}
The heat flux contributes to all three: to the angular- and longitudinal-momentum fluxes through the momentum $\gamma\Omega q$ and $\gamma Vq$ that it carries.

\subsection{Reduced equations}
The heat flux follows from contracting $T^r{}_\mu$ with $\chi^\mu=U^\mu/\gamma=(1,0,\Omega,V)$. Since $T^{r}{}_\mu U^\mu=-q$ in the Eckart frame, $r T^r{}_\mu\chi^\mu=-\KE+\Omega\KL+V\KP=-rq/\gamma$, that is,
\begin{equation}
q=\frac{\gamma}{r}\left(\KE-\Omega\KL-V\KP\right).
\label{q}
\end{equation}
The quantity $rq/\gamma$ is therefore the radial flux of the Killing energy associated with the local co-moving Killing field $\partial_t+\Omega\partial_\phi+V\partial_z$, evaluated at radius $r$; at an interface it is the heat received by a thermostat that moves with the interface, as in Ref.~\cite{Paper1}. Eliminating $q$ from Eqs.~\eqref{fluxes2} with Eqs.~\eqref{srt}--\eqref{srz} gives
\begin{align}
\eta r^3\gamma\,\Omega'&=r^2\Omega\KE-\KL,\label{omega}\\
\eta r\gamma\,V'&=V\KE-\KP.\label{V}
\end{align}
Together with Eq.~\eqref{eckart},
\begin{equation}
T'=T\gamma^2r\Omega^2-\frac{\gamma}{\kappa r}\left(\KE-\Omega\KL-V\KP\right).
\label{T}
\end{equation}
Equations \eqref{omega}--\eqref{T} are three first-order equations with three unknown constants; prescribing $\Omega$, $V$ and $T$ at both interfaces closes the problem. For $V\equiv0$ they reduce to Eqs.~(24) and (27) of Ref.~\cite{Paper1} [Eqs.~(22) and (25) of its first version]. As in that case, the velocity gradients are multiplied by a single power of the Lorentz factor, which now contains both velocity components; the axial motion couples to the rotation through $\gamma$ and through the common energy flux $\KE$. For constant $\eta$ the velocity equations do not contain $T$, so that $T$ affects the velocities only through the value of $\KE$ selected by the thermal boundary conditions.

The radial momentum balance does not contain viscous or heat-flux terms, because $\sigma^{rr}=0$ and the heat-flux contributions cancel:
\begin{equation}
P'=(e+P)\gamma^2r\Omega^2 .
\label{pressure}
\end{equation}
The pressure is then fixed by an equation of state and one reference value. Equations~\eqref{omega}--\eqref{T} do not depend on the equation of state when $\eta$ and $\kappa$ are prescribed.

\subsection{Energy balance and the zero-heat-flux approximation}
The comoving energy equation for this flow, $\nabla_\mu q^\mu+q^\mu a_\mu=\Phi$, is satisfied identically by Eqs.~\eqref{q}--\eqref{V}. In terms of $Q=\KE-\Omega\KL-V\KP=rq/\gamma$,
\begin{equation}
\begin{aligned}Q'&=-\Omega'\KL-V'\KP\\&=\eta r\gamma\left[(r\Omega')^2+V'^2\right]-\KE\left(v_\phi\,r\Omega'+VV'\right).\end{aligned}
\label{Qprime}
\end{equation}
Inserting Eqs.~\eqref{fluxes2} instead of Eqs.~\eqref{omega} and \eqref{V} gives the equivalent form
\begin{equation}
Q'=\frac{r\Phi}{\gamma}-r\gamma q\left(v_\phi\,r\Omega'+VV'\right),
\label{Qphi}
\end{equation}
since $2\eta(r^2\Omega'\sigma^{r\phi}+V'\sigma^{rz})=\Phi/\gamma$ by Eqs.~\eqref{srphi}, \eqref{srz} and \eqref{Phi}.

\begin{proposition}[Zero heat flux]\label{prop:zeroq}
If $q\equiv0$ on an interval, then $\Phi\equiv0$ there, and hence $\Omega'=V'=0$.
\end{proposition}
\begin{proof}
With $q\equiv0$ the comoving energy equation reduces to $\Phi=0$; Proposition~\ref{prop:pos} then gives $\Omega'=V'=0$.
\end{proof}
A zero-heat-flux model, in which $\KL$ and $\KP$ are constant and $q$ is set to zero, therefore cannot satisfy the energy balance. In that model Eq.~\eqref{q} defines a local energy flux $\Omega\KL+V\KP$, whose derivative, $\Omega'\KL+V'\KP$, is $-r\Phi/\gamma$ by the algebraic identity behind Eq.~\eqref{Qphi}, taken with $q=0$. The model thus requires a distributed energy sink equal to $\Phi/\gamma$ per unit volume, as in the purely rotating case \cite{Paper1}. The corresponding source in $\nabla_\mu T^{\mu\nu}$, $G^\nu=-(\Phi/\gamma)\delta^\nu_t$, is not isotropic in the fluid rest frame: its projection orthogonal to $U^\mu$ is nonzero (for example, $h^\phi{}_\nu G^\nu=\gamma\Omega\Phi$), so that it also exerts azimuthal and axial forces. It therefore differs from a comoving cooling term $-\Lambda U^\nu$, which removes angular and axial momentum together with energy and makes $\KL$ and $\KP$ nonconstant. Its velocity equations, obtained by setting $\KE=\Omega\KL+V\KP$ in Eqs.~\eqref{omega} and \eqref{V}, are
\begin{align}
\eta r^3\gamma\,\Omega'&=-\left[(1-v_\phi^2)\KL-r^2\Omega V\KP\right],\\
\eta r\gamma\,V'&=-\left[(1-V^2)\KP-\Omega V\KL\right],
\end{align}
which reduce to the cubic-factor equation of Ref.~\cite{Paper1} for $V=0$.

\subsection{Thermal boundary conditions and conductivity independence}
Let $\mu(r)=\exp(-\int_{R_1}^r\gamma^2s\Omega^2\,\dd s)$. Equation~\eqref{T} can be written $(\mu T)'=-\mu\gamma Q/(\kappa r)$, so that, for constant $\kappa$,
\begin{equation}
\mu(R_2)T_2-T_1=-\frac1\kappa\int_{R_1}^{R_2}\frac{\mu\gamma}{r}\left(\KE-\Omega\KL-V\KP\right)\dd r.
\label{integral}
\end{equation}
This is the helical form of the integral relation of Ref.~\cite{Paper1}.

\begin{proposition}[Conductivity-independent solutions]\label{prop:kappa}
(i) If the interface temperatures satisfy $T_2/T_1=1/\mu(R_2)=\exp(\int_{R_1}^{R_2}\gamma^2r\Omega^2\dd r)$ (balanced interfaces), the velocities and the three fluxes are independent of $\kappa$; they are determined by Eqs.~\eqref{omega} and \eqref{V}, the four velocity conditions and the condition that the integral in Eq.~\eqref{integral} vanishes. (ii) If the spine-side interface is insulating, $q(R_1)=0$, then $\KE=\Omega_1\KL+V_1\KP$ and the velocities and fluxes are again independent of $\kappa$. (iii) For $\Omega\equiv0$, $\mu\equiv1$, and balanced interfaces are interfaces at equal temperature.
\end{proposition}
\begin{proof}
In (i) the left side of Eq.~\eqref{integral} vanishes, and the remaining conditions contain only velocities and fluxes. In (ii) Eq.~\eqref{q} at $R_1$ gives the stated relation. (iii) follows from $a^r=0$.
\end{proof}
The balanced ratio depends on the velocity solution, so in (i) it is a consequence of the flow rather than a datum; as in Ref.~\cite{Paper1}, the same solution is obtained as $\kappa\to0$ at fixed interface temperatures. Multiplying Eq.~\eqref{integral} by $\kappa$ shows this: for fixed $T_1,T_2$ and fluxes that remain bounded, the integral tends to zero as $\kappa\to0$, which is the condition of (i). The approach is confirmed numerically in Sec.~\ref{sec:results}. Condition (ii) corresponds to a layer in which all the dissipated energy leaves through the sheath side.

\subsection{Exact solution for axial shear}
\label{sec:axial}
Let $\Omega\equiv0$, $V=\tanh\psi$, with $\psi$ the rapidity, so that $\gamma=\cosh\psi$. Equation~\eqref{V} becomes linear in $\sinh\psi$ and $\cosh\psi$,
\begin{equation}
\eta r\psi'=\KE\sinh\psi-\KP\cosh\psi .
\label{psi}
\end{equation}
For $|\KP|>|\KE|$ write $\KE=k\sinh\psi_0$, $\KP=k\cosh\psi_0$, with $k=\mathrm{sgn}(\KP)\sqrt{\KP^2-\KE^2}$. Then $\eta r(\psi-\psi_0)'=-k\cosh(\psi-\psi_0)$, which integrates to
\begin{equation}
\sinh(\psi-\psi_0)=\tan\!\left(C-\frac{k}{\eta}\ln r\right),
\label{axialexact}
\end{equation}
and Eq.~\eqref{T} with $a^r=0$ gives
\begin{equation}
T=T_*+\frac{\eta}{\kappa}\ln\cos\!\left(C-\frac{k}{\eta}\ln r\right).
\label{Taxial}
\end{equation}

\begin{proposition}[Axial flow with equal interface temperatures]\label{prop:axial}
For $\Omega\equiv0$, interface rapidities $\psi_1,\psi_2$ and $T(R_1)=T(R_2)=T_w$, let $\ell=\ln(R_2/R_1)$ and $\Delta\psi=\psi_1-\psi_2$. Then $\psi_0=(\psi_1+\psi_2)/2$, $C=(k/\eta)\ln\sqrt{R_1R_2}$,
\begin{equation}
k=\frac{2\eta}{\ell}\arctan\left[\sinh\frac{\Delta\psi}{2}\right],
\label{k}
\end{equation}
$\KE=k\sinh\psi_0$, $\KP=k\cosh\psi_0$, and none of these depends on $\kappa$. The maximum temperature is reached at $r=\sqrt{R_1R_2}$ and is
\begin{equation}
T_{\max}-T_w=\frac{\eta}{\kappa}\ln\cosh\frac{\Delta\psi}{2}.
\label{Tmax}
\end{equation}
\end{proposition}
\begin{proof}
For $\Omega\equiv0$, Eq.~\eqref{T} reads $\kappa rT'=-\gamma Q$ with $\gamma Q=\KE\cosh\psi-\KP\sinh\psi$. If $|\KE|\ge|\KP|$, $\gamma Q$ has the sign of $\KE$ everywhere [it equals $k'\cosh(\psi-\psi_E)$, with $\KP=k'\sinh\psi_E$ and $k'=\mathrm{sgn}(\KE)(\KE^2-\KP^2)^{1/2}$ for $|\KE|>|\KP|$, and $\KE e^{\mp\psi}$ for $\KE=\pm\KP$], so that $T$ is strictly monotonic unless $\KE=\KP=0$, in which case $\psi$ is constant. For $\psi_1\neq\psi_2$, equal interface temperatures therefore require $|\KP|>|\KE|$, the case treated above. The argument $\vartheta=C-(k/\eta)\ln r$ of Eqs.~\eqref{axialexact} and \eqref{Taxial} equals $\arctan\sinh(\psi-\psi_0)$ and so lies in $(-\pi/2,\pi/2)$. Equal temperatures in Eq.~\eqref{Taxial} require $\cos\vartheta(R_1)=\cos\vartheta(R_2)$, hence $\vartheta(R_1)=\pm\vartheta(R_2)$; the upper sign would require $k=0$ and thus $\psi_1=\psi_2$, so $\vartheta(R_1)=-\vartheta(R_2)$, which gives $C=(k/\eta)\ln\sqrt{R_1R_2}$ and an argument antisymmetric in $\ln r$ about $\ln\sqrt{R_1R_2}$. Equation~\eqref{axialexact} at the two interfaces then gives $\psi_1-\psi_0=-(\psi_2-\psi_0)$ and $\sinh(\Delta\psi/2)=\tan(k\ell/2\eta)$. The temperature maximum is at zero argument, where $T-T_w=-(\eta/\kappa)\ln\cos(k\ell/2\eta)$, and $\cos(\arctan x)=(1+x^2)^{-1/2}$ with $x=\sinh(\Delta\psi/2)$ gives Eq.~\eqref{Tmax}.
\end{proof}
With $c$ restored, Eq.~\eqref{Tmax} reads $\eta c^2\ln\cosh(\Delta\psi/2)/\kappa$; for small rapidities it reduces to the classical Brinkman value $\eta(\Delta V)^2/(8\kappa)$. The spatial four-velocity $\gamma V=\sinh\psi$, measured in the frame of rapidity $\psi_0$, has the tangent form of the planar solution of Ref.~\cite{Gavassino2026}, with $\ln r$ in place of the distance across the gap. In the frame of rapidity $\psi_0$ the energy flux vanishes; that frame is the mean-rapidity frame of the two interfaces. The temperature excess depends on the interface velocities only through $\Delta\psi$, as required by invariance under axial boosts (Sec.~\ref{sec:boost}), and not on the radii.

\subsection{Lorentz covariance along the axis}
\label{sec:boost}
A boost along $z$ maps the symmetry class of Eq.~\eqref{U} into itself. In a frame moving with speed $\beta$ along $+z$, the fluxes are
\begin{equation}
\begin{aligned}\KE&\to\gamma_\beta(\KE-\beta\KP),\qquad \KL\to\KL,\\ \KP&\to\gamma_\beta(\KP-\beta\KE),\end{aligned}
\label{boostflux}
\end{equation}
and $T$, $q$ and $\Phi$ are invariant. In particular, if $(\Omega_0,T_0)$ with fluxes $(K_E^{(0)},K_L^{(0)})$ is a solution of the purely rotating problem, then, in a frame moving with speed $-\beta$, $\Omega=\Omega_0/\gamma_\beta$, $V=\beta$, $T=T_0$, with $\KE=\gamma_\beta K_E^{(0)}$, $\KL=K_L^{(0)}$ and $\KP=\beta\gamma_\beta K_E^{(0)}$, is a solution of Eqs.~\eqref{omega}--\eqref{T}. This can be checked directly: the total Lorentz factor is $\gamma=\gamma_\beta\gamma_0$, with $\gamma_0=(1-r^2\Omega_0^2)^{-1/2}$, so that $\gamma\Omega'=\gamma_0\Omega_0'$ and $\gamma^2r\Omega^2=\gamma_0^2r\Omega_0^2$; Eq.~\eqref{omega} reduces to its purely rotating form; both sides of Eq.~\eqref{V} vanish; and $\KE-\Omega\KL-V\KP=(K_E^{(0)}-\Omega_0K_L^{(0)})/\gamma_\beta$, so that $\gamma Q$ and hence Eq.~\eqref{T} are unchanged. The map was also confirmed numerically (Appendix~\ref{app:verification}). A uniform axial velocity therefore produces no shear and no heating of its own. It changes the laboratory-frame angular velocity, through time dilation, and the laboratory-frame fluxes. When interface velocities are compared at fixed laboratory values, part of any relativistic modification is of this kinematic origin; Fig.~\ref{fig:coupling}(a) separates it.

\subsection{Limits and regularity on the axis}
For velocities of order $\epsilon$ and fluxes $\KL,\KP=O(\epsilon)$, $\KE=O(\epsilon^2)$, Eqs.~\eqref{omega} and \eqref{V} become $\eta r^3\Omega'=-\KL$ and $\eta rV'=-\KP$ to leading order, which yield Eqs.~\eqref{classical}; the relative corrections are $O(\epsilon^2)$. In the narrow-gap limit, $R_2-R_1\ll R_1$, the same calculation in Cartesian coordinates gives the planar equations $\eta\gamma v_y'=v_y\KE-K_y$, $\eta\gamma V'=V\KE-\KP$ and $q=\gamma(\KE-v_yK_y-V\KP)$, with $a^\mu=0$; these were also verified symbolically.

\begin{proposition}[No sheared stationary jet including the axis]\label{prop:axis}
Suppose the solution extends to $r=0$ and $T^{\mu\nu}$ has bounded Cartesian components there. Then $\KE=\KL=\KP=0$, the flow is rigid, $\Omega'=V'=0$, $q\equiv0$, and $T/\gamma$ is constant.
\end{proposition}
\begin{proof}
In terms of the orthonormal components, $\KE=rT^{\hat r\hat t}$, $\KL=r^2T^{\hat r\hat\phi}$ and $\KP=rT^{\hat r\hat z}$. These tend to zero as $r\to0$ and are constant, so they vanish. Equations~\eqref{omega} and \eqref{V} then give $\Omega'=V'=0$, Eq.~\eqref{q} gives $q=0$, and Eq.~\eqref{T} becomes $(\ln T)'=\gamma^2r\Omega^2=(\ln\gamma)'$ for constant $\Omega$ and $V$, the analogue for rigid motion of the Tolman--Ehrenfest relation \cite{TolmanEhrenfest1930}.
\end{proof}
The Newtonian counterpart, $a_2=c_2=0$ in Eq.~\eqref{classical}, is elementary, and the result is not specifically relativistic. Its content here is that the heat flux cannot remove the obstruction: a stationary, source-free, axially uniform viscous column cannot sustain differential rotation or longitudinal shear about its own axis. In a jet the shear must be maintained by axial evolution, external driving, other stresses or a non-dissipative core; the annular model of this paper describes the shear layer only, with interface conditions imposed by the adjacent regions.

\section{Numerical method and results}
\label{sec:results}
\subsection{Problem and method}
Lengths are scaled by $R_1$, and $\eta=T_w=1$, where $T_w$ is a reference interface temperature, so that the conduction parameter $\lambda=\kappa T_w/(\eta c^2)$ equals $\kappa$, as in the benchmark normalization of Ref.~\cite{Paper1}; the Brinkman number is $V^2/\lambda$. All results use $R_2/R_1=2$ and constant $\eta$ and $\kappa$. Equations~\eqref{omega}--\eqref{T} with the three flux constants as unknown parameters are solved with the collocation method of Ref.~\cite{KierzenkaShampine2001} (SciPy \texttt{solve\_bvp}), with relative tolerance $10^{-11}$; the classical profiles~\eqref{classical} are the initial guess. Balanced interfaces are solved with two auxiliary states, $\ln\mu$ and the integral in Eq.~\eqref{integral}. The checks are summarized in Appendix~\ref{app:verification}. For $V\equiv0$, all twelve flux constants of Table~V of Ref.~\cite{Paper1} (Table~IV of its first version), for zero heat flux, for $\lambda\to0$ and for equal temperatures, are reproduced to a relative deviation of $6.4\times10^{-10}$, and the numerical axial solution agrees with Proposition~\ref{prop:axial} to $10^{-14}$.

The fiducial case has $V_1=0.9$, $V_2=0.4$, $R_1\Omega_1=0.2$ and $R_2\Omega_2=0.05$, with the faster, more rapidly rotating fluid on the spine side ($\gamma_1=2.58$, $\gamma_2=1.09$). These interface values are chosen for illustration. Four models are compared, all with $T(R_1)=T(R_2)=T_w$ and $\lambda=1$: the classical model N with the same interface values; SR-R, with the same rotation and $V\equiv0$; SR-A, with the same axial velocities and $\Omega\equiv0$; and SR-H, with both.

The fiducial base flow is not expected to be stable at large Reynolds number. In the SR-H solution the specific angular momentum $u_\phi=\gamma r^2\Omega$ decreases monotonically from $0.516$ at the spine-side interface to $0.109$ at the sheath-side interface, and the classical quantity $r^2\Omega$ also decreases outward beyond $r\approx1.25R_1$, from $0.213$ to $0.100$. The classical Rayleigh criterion, which requires $(r^2\Omega)^2$ not to decrease outward, is therefore violated over most of the layer. In its relativistic form \cite{GourgouliatosKomissarov2018} the criterion involves the radial variation of $(e+P)u_\phi^2$, compared with a relativistic Mach number of the rotation that accounts for compressibility. Since $e+P$ is not specified here, the criterion cannot be evaluated; for a nearly uniform $e+P$, however, $(e+P)u_\phi^2$ decreases by a factor of $22$ across the layer, and the inviscid flow is then expected to be centrifugally unstable. The axial shear is, in addition, inviscidly unstable to Kelvin--Helmholtz modes, and in classical spiral Couette flow centrifugal and shear instabilities compete \cite{MeseguerMarques2000}. The laminar solutions are therefore relevant only for Reynolds numbers of order $(e+P)R_1/(\eta c)$ below a critical value that is not determined here, while the continuum description requires that number to be large compared with unity (Sec.~\ref{sec:scope}). They are the base flow for a stability analysis that is left to subsequent work.

\begin{figure}
\includegraphics[width=\columnwidth]{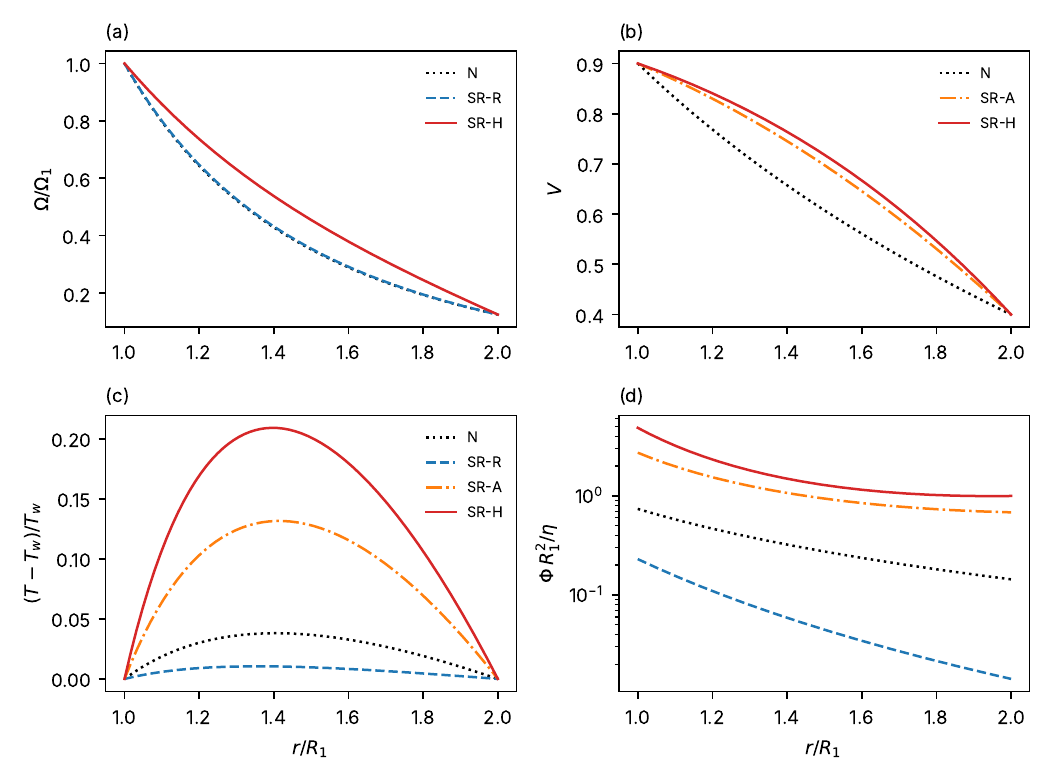}
\caption{Profiles for the four models of Table~\ref{tab:cases}: (a) angular velocity, (b) axial velocity, (c) temperature excess and (d) viscous heating rate. $R_2/R_1=2$, $\lambda=1$, equal interface temperatures. The SR-A curve in (b) and (c) is the exact solution of Proposition~\ref{prop:axial}.}
\label{fig:profiles}
\end{figure}

\begin{table*}
\caption{Flux constants, mechanical power $P_{\rm mech}$ [Eq.~\eqref{Pmech}] and integrated rest-frame heating $\mathcal D=\int r\Phi\,\dd r$ for the fiducial interface velocities. The classical fluxes are $K_{L,\rm cl}=0.46667$ and $K_{P,\rm cl}=0.72135$; $\lambda=1$ unless stated. For balanced and insulated interfaces the velocities and fluxes do not depend on $\lambda$.}
\label{tab:cases}
\begin{ruledtabular}
\begin{tabular}{lcccccccc}
Model & $\KE$ & $\KL$ & $\KP$ & $\KL/K_{L,\rm cl}$ & $\KP/K_{P,\rm cl}$ & $P_{\rm mech}$ & $\mathcal D$ & $T_{\max}-T_w$\\
\midrule
N (classical) & 0.51223 & 0.46667 & 0.72135 & 1 & 1 & 0.44234 & 0.44234 & 0.03807\\
SR-R ($V\equiv0$) & 0.06196 & 0.48226 & 0 & 1.03340 & -- & 0.08439 & 0.08516 & 0.01051\\
SR-A ($\Omega\equiv0$) & 1.58748 & 0 & 2.14859 & -- & 2.97857 & 1.07429 & 1.58872 & 0.13157\\
SR-H, equal $T$ & 2.19529 & 1.22953 & 2.63875 & 2.63470 & 3.65809 & 1.53454 & 2.33547 & 0.20911\\
SR-H, balanced & 2.06117 & 1.19964 & 2.53734 & 2.57066 & 3.51750 & 1.47861 & 2.33361 & --\\
SR-H, insulated spine side & 3.87703 & 1.60565 & 3.95100 & 3.44067 & 5.47726 & 2.25649 & 2.43339 & --\\
SR-H, zero heat flux & -- & 1.36355 & 2.89929 & 2.92190 & 4.01927 & 1.68827 & 2.53711 & --\\
\end{tabular}
\end{ruledtabular}
\end{table*}

\subsection{Coupling of rotational and longitudinal shear}
\begin{figure*}
\includegraphics[width=\textwidth]{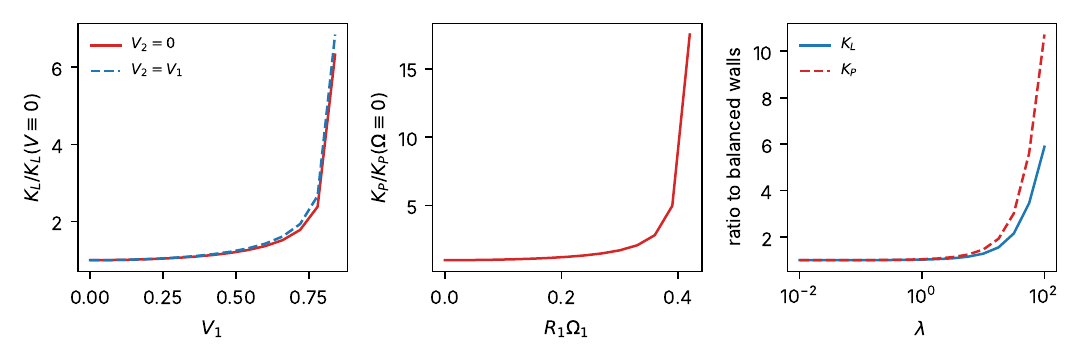}
\caption{(a) Angular-momentum flux for $R_1\Omega_1=0.5$, $\Omega_2=0$, relative to $V\equiv0$, as a function of $V_1$, with $V_2=0$ (solid) or $V_2=V_1$ (dashed, uniform axial motion). (b) Axial momentum flux for $V_1=0.9$, $V_2=0.4$, $\Omega_2=0$, relative to $\Omega\equiv0$, as a function of $R_1\Omega_1$. (c) Fiducial fluxes with equal interface temperatures as functions of the conduction parameter $\lambda$, relative to the balanced-interface (conductivity-independent) values. All with $R_2/R_1=2$ and equal interface temperatures.}
\label{fig:coupling}
\end{figure*}

Table~\ref{tab:cases} and Fig.~\ref{fig:profiles} summarize the fiducial results. Without axial motion the rotation is only weakly relativistic, and the angular-momentum flux exceeds its classical value by $3.3\%$. With the axial motion of the spine and sheath added, the same interface rotation gives $\KL/K_{L,\rm cl}=2.63$; the angular-velocity profile is raised above the classical one throughout the layer [Fig.~\ref{fig:profiles}(a)]. The axial momentum flux is $2.98$ times its classical value without rotation and $3.66$ times with it. Rotation of only $0.2c$ therefore increases the longitudinal momentum transport by $23\%$, while the axial motion increases the angular-momentum transport by a factor of $2.55$. The asymmetry reflects the larger Lorentz factor associated with the axial motion. Most of the factor $2.55$ is kinematic. Uniform axial motion produces no shear and no heating of its own (Sec.~\ref{sec:boost}), yet with the same interface rotation it gives $\KL/K_{L,\rm cl}=1.13$ for $V\equiv0.4$ and $2.77$ for $V\equiv0.9$, because the laboratory-frame rotation is slowed by time dilation and the interface conditions then correspond to faster rotation in the fluid frame. The fiducial value lies between these two references. The coupling between the two shear rates is isolated more directly by the comparison in Fig.~\ref{fig:coupling}(a).

Figure~\ref{fig:coupling}(a) shows the angular-momentum flux for $R_1\Omega_1=0.5$, $\Omega_2=0$ as a function of the spine axial velocity, for a sheath at rest and for uniform axial motion. The two curves are close: most of the increase in $\KL$ arises from the overall Lorentz factor, and therefore from time dilation in the laboratory frame, rather than from the axial shear itself. For $V_1=0.84$, the flux is $6.3$ and $6.8$ times its value without axial motion, respectively. Figure~\ref{fig:coupling}(b) shows the corresponding effect of rotation on $\KP$ for $V_1=0.9$, $V_2=0.4$. Both effects increase steeply as the spine approaches $v_\phi^2+V^2=1$ in the computed range.

\subsection{Heating and energy transport}
The heating rate $\Phi$ is defined per unit proper volume and proper time. Its integral over coordinate volume, $\mathcal D=\int r\Phi\,\dd r$, is therefore not the energy dissipated per unit laboratory time. The frame-consistent measure is the mechanical power supplied by the interfaces per unit length (divided by $2\pi$),
\begin{equation}
P_{\rm mech}=(\Omega_1-\Omega_2)\KL+(V_1-V_2)\KP=Q(R_2)-Q(R_1),
\label{Pmech}
\end{equation}
where the second equality follows from the first form of Eq.~\eqref{Qprime}: the work done by the interfaces leaves the layer as Killing heat. By Eq.~\eqref{Qphi}, $P_{\rm mech}=\int r\Phi/\gamma\,\dd r$ up to the term in $q$, which is the work of the heat flux against the change of the Lorentz factor. For the classical model $P_{\rm mech}=\mathcal D$. In the fiducial SR-H case $P_{\rm mech}=1.535$ exceeds the sum of the separately computed rotational and axial values, $0.084+1.074=1.159$, by $32\%$ (Table~\ref{tab:cases}). The excess arises both from the mixed term in Eq.~\eqref{Phi} and from the larger Lorentz factor of the combined motion. In the SR-H case $\int r\Phi/\gamma\,\dd r=1.477$, and the term in $q$ contributes the remaining $4\%$. The integral $\mathcal D$ gives a larger excess, $40\%$, because, without the factor $1/\gamma$, it weights the rapidly moving spine side more heavily. The maximum temperature excess is $0.209T_w$, compared with $0.038T_w$ in the classical model and $0.132T_w$ for axial shear alone. The Killing heat leaves through both interfaces, $0.43$ through the spine side and $1.11$ through the sheath side in units of $\eta$. The rest-frame heat fluxes $|rq|$ at the two interfaces, $1.10$ and $1.21$, are larger by the local Lorentz factors, so that the spine side removes considerably less energy in the laboratory frame than the rest-frame values suggest. The temperature maximum lies at $r=1.40R_1$, close to the geometric-mean radius at which it lies for axial shear alone.

\begin{figure*}
\includegraphics[width=0.8\textwidth]{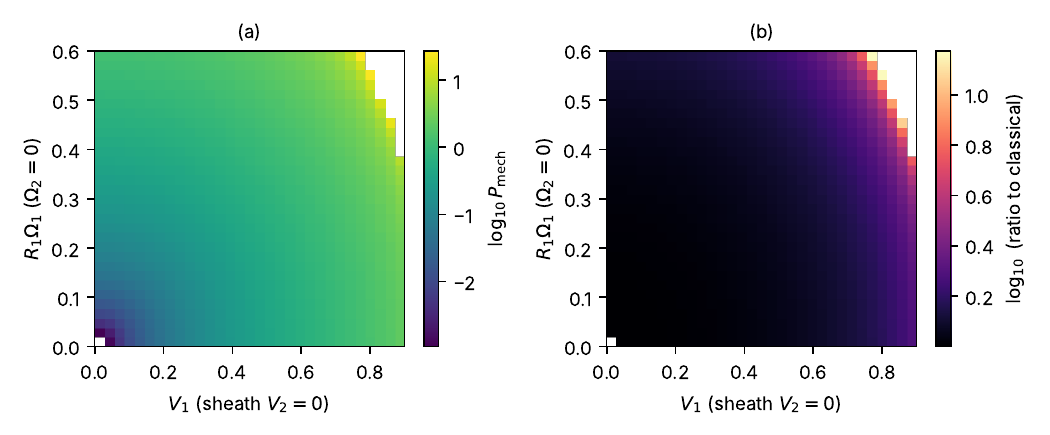}
\caption{(a) Mechanical power $P_{\rm mech}$ dissipated in the layer, Eq.~\eqref{Pmech}, and (b) its ratio to the classical value, as functions of the spine-side velocities, with $\Omega_2=V_2=0$, $R_2/R_1=2$, $\lambda=1$ and equal interface temperatures. The blank region is $v_{\phi1}^2+V_1^2>0.97$.}
\label{fig:map}
\end{figure*}

Figure~\ref{fig:map} shows $P_{\rm mech}$ over the plane of spine velocities $(R_1\Omega_1,V_1)$ with a sheath at rest, and its ratio to the classical value $K_{L,\rm cl}^2(1-R_1^2/R_2^2)/(2R_1^2)+K_{P,\rm cl}^2\ln(R_2/R_1)$, with $\eta=1$. Over the admissible domain $v_{\phi1}^2+V_1^2\le0.97$ the ratio ranges from $1.0002$ to $15.0$. It exceeds 2 only close to the limiting speed, on $9\%$ of the computed points.

\subsection{Thermal conditions and conductivity}
With equal interface temperatures the fluxes depend on $\lambda$ [Fig.~\ref{fig:coupling}(c)]. As $\lambda\to0$ they approach the balanced-interface values of Proposition~\ref{prop:kappa}(i), with a maximum relative deviation of the three fluxes of $6.4\times10^{-4}$ at $\lambda=0.01$, as found for purely rotating flow in Ref.~\cite{Paper1}. For large $\lambda$ they increase approximately in proportion to $\lambda$, because equal interface temperatures differ from the balanced ratio, $T_2/T_1=1/\mu(R_2)$, and a large conductivity converts this mismatch into a large heat flux. For purely axial shear there is no mismatch, and the fluxes are independent of $\lambda$ (Proposition~\ref{prop:axial}; verified to $4\times10^{-16}$). An insulating spine-side interface increases both fluxes substantially (Table~\ref{tab:cases}). The thermal condition at the interfaces is therefore a physical input of the model.

The zero-heat-flux model overestimates $\KL$ and $\KP$ by $11\%$ and $10\%$ relative to the equal-temperature solution, and by $14\%$ relative to the balanced one. The distributed sink $\Phi/\gamma$ that it requires integrates to the mechanical power of that model, $1.688$, which is $67\%$ of its integrated rest-frame heating $\mathcal D=2.537$; the numerical solution satisfies $\dd(\Omega\KL+V\KP)/\dd r=-r\Phi/\gamma$ to the accuracy of the finite-difference derivative ($1.3\times10^{-4}$).

\subsection{Nonrelativistic limit}
Scaling all four interface velocities by a common factor, with $\epsilon=V_1$, gives $\KL/K_{L,\rm cl}-1=0.5724\,\epsilon^2$ and $\KP/K_{P,\rm cl}-1=0.8721\,\epsilon^2$ to leading order (the coefficients change by less than $1.4\times10^{-3}$ between $\epsilon=0.05$ and $0.025$). A perturbation expansion of Eqs.~\eqref{omega}--\eqref{T} to third order in $\epsilon$, which requires only quadratures of the classical profiles, gives the coefficients $0.57216$ and $0.87170$ analytically, in agreement with the extrapolated values to $3\times10^{-4}$. The relativistic corrections are therefore of second order in the velocities, as expected.

\section{Magnetized flow I: imposed external field}
\label{sec:mhdA}
\subsection{Field, current and force}
The fluid is now taken to be an electrical conductor with scalar conductivity $\sigma_e$, in Heaviside--Lorentz units with $c=1$. With $F_{\hat i\hat 0}=E_i$ and $F_{\hat i\hat j}=\epsilon_{ijk}B^k$ in the laboratory orthonormal frame, Maxwell's equations are $\nabla_\nu F^{\mu\nu}=J^\mu$, the Lorentz force density on the fluid is $f_\nu=F_{\nu\alpha}J^\alpha$, and the relativistic Ohm law, as used in resistive relativistic MHD \cite{Komissarov2007,Palenzuela2009}, is
\begin{equation}
J^\mu=\sigma_e e^\mu+\rho'U^\mu,\qquad e^\mu=F^{\mu\nu}U_\nu ,
\label{ohm}
\end{equation}
where $e^\mu$ is the comoving electric field, $e^{\hat t}=\gamma\,\mathbf v\cdot\mathbf E$ and $(e^{\hat r},e^{\hat\phi},e^{\hat z})=\gamma(\mathbf E+\mathbf v\times\mathbf B)$ in vector notation, and $\rho'=-U_\mu J^\mu$ is the comoving charge density. The field shares the symmetry of the flow. Then $\nabla\cdot\mathbf B=0$ gives $(rB_{\hat r})'=0$; stationarity gives $\nabla\times\mathbf E=0$, so that $E_z$ is uniform, and, since the circulation of $\mathbf E$ around a circle $r=\mathrm{const}$ equals minus the rate of change of the enclosed axial flux, $E_{\hat\phi}=0$. Hence
\begin{equation}
B_{\hat r}=\frac{b}{r},\qquad E_{\hat\phi}=0,\qquad E_z=E_0,
\label{fieldsym}
\end{equation}
with constants $b$ and $E_0$; $B_{\hat\phi}(r)$ and $B_z(r)$ are free. The fields $B_{\hat\phi}\propto1/r$ and uniform $B_z$ are current-free in the annulus and are produced by sources outside the layer, for example an axial current in the spine. The radial field is also current-free in the annulus, but it differs in one respect: the magnetic flux $2\pi b$ per unit length is the same through every coaxial cylinder, so that it must enter the layer through the spine-side interface. If the $z$ independence held everywhere, the field lines would have to originate on the axis, and no distribution of currents produces such a field. The radial field is therefore understood as the local form of a diverging poloidal field: the radial flux is supplied by the axial magnetic flux $\Phi_s$ of the spine, which, by $\nabla\cdot\mathbf B=0$, decreases along the jet as $\dd\Phi_s/\dd z=-2\pi b$. The model applies over an axial length short compared with $\Phi_s/(2\pi|b|)$; for a uniform spine field $B_s$, with $\Phi_s=\pi R_1^2B_s$, an axial length $R_1$ requires $B_s\gg2B_{\hat r}(R_1)$, that is $B_s\gg6$ for $\mathrm{Ha}=3$ in the units of Sec.~\ref{sec:mhdresults}. The $z$ dependence of the field and of the flow over that length is neglected. The constant $E_0$ is fixed by the external circuit. The rotation of the fluid in the radial field drives an axial current, and the net axial current carried by the layer per unit length, $I_z=2\pi\int_{R_1}^{R_2}rJ^z\,\dd r$, can be nonzero only if it closes outside the layer. Two conditions are considered. In the default case the layer carries no net axial current, $I_z=0$, which determines $E_0$ as part of the solution; this applies when no return path exists outside the layer. In the short-circuit case $E_0=0$, so that the current closes outside through a path of negligible resistance; this case is given for comparison.

Since $U^r=0$, the radial component of Eq.~\eqref{ohm} requires $e^r=0$ for any $\sigma_e>0$, which fixes the radial electric field,
\begin{equation}
E_{\hat r}=VB_{\hat\phi}-r\Omega B_z ,
\label{Er}
\end{equation}
and a space charge $\rho_q=(rE_{\hat r})'/r$. The radial balance~\eqref{pressure} acquires the term $f_r=\rho_qE_{\hat r}+(\mathbf J\times\mathbf B)_{\hat r}$, which is not evaluated here. The other components of the force change the three Killing balances to
\begin{equation}
\KE'=-rf_t,\qquad \KL'=rf_\phi,\qquad \KP'=rf_z ,
\label{forcedflux}
\end{equation}
where $\KE,\KL,\KP$ now denote the fluid parts of the fluxes, Eqs.~\eqref{fluxes2}, which are no longer constant. Because Eqs.~\eqref{q}--\eqref{T} were obtained algebraically from Eqs.~\eqref{fluxes2}, they continue to hold with the local values $\KE(r),\KL(r),\KP(r)$. The problem therefore becomes a system of six first-order equations for $\Omega,V,T,\KE,\KL,\KP$ with the same six interface conditions. Contracting $\nabla_\mu T^{\mu\nu}_{\rm fluid}=F^{\nu\alpha}J_\alpha$ with $U_\nu$ shows that the comoving energy equation becomes $\nabla_\mu q^\mu+q^\mu a_\mu=\Phi+\sigma_e e_\mu e^\mu$: Joule heating, which is nonnegative, is added to the viscous heating. Since the electromagnetic forces do not contain $T$, the velocity and flux equations remain independent of $T$ for constant $\eta$, and Proposition~\ref{prop:kappa} continues to hold with the local fluxes.

\begin{proposition}[Net torque and net axial current]\label{prop:torque}
For the field~\eqref{fieldsym}, with or without the induced field,
\begin{equation}
\begin{aligned}\KL(R_2)-\KL(R_1)&=\frac{bI_z}{2\pi},\\ \KE(R_2)-\KE(R_1)&=\frac{E_0I_z}{2\pi}.\end{aligned}
\label{torque}
\end{equation}
For a layer that carries no net axial current, the field exerts no net torque on the fluid and does no net work on it.
\end{proposition}
\begin{proof}
With $J^r=0$ and $E_{\hat\phi}=0$, $f_{\hat\phi}=J_zB_{\hat r}$, so that the coordinate component is $f_\phi=rf_{\hat\phi}=bJ^z$; and $f_t=-\mathbf J\cdot\mathbf E=-E_0J^z$. Integrating Eqs.~\eqref{forcedflux} across the layer gives Eqs.~\eqref{torque}.
\end{proof}
The magnetic braking of the rotation is therefore controlled by the external circuit as much as by the field. In the nonrelativistic limit $f_\phi=-\sigma_eb^2(\Omega-\Omega_c)$, with $\Omega_c=E_0/b$ (Sec.~\ref{sec:imposed}). With $I_z=0$ the force therefore brakes the part of the layer that rotates faster than $\Omega_c$ and accelerates the part that rotates more slowly, and angular momentum is redistributed within the layer rather than removed from it. The axial motion is not subject to this constraint, because the azimuthal current that brakes it closes within the layer.

\begin{proposition}[No coupling without a radial field]\label{prop:nob}
If $b=0$ and $E_0=0$, then $f_t=f_\phi=f_z=0$ for arbitrary $B_{\hat\phi}(r)$ and $B_z(r)$, whether or not the induced field is included. The velocity and temperature profiles and the three fluxes are then identical to the hydrodynamic solution; the field affects only the radial pressure balance.
\end{proposition}
\begin{proof}
In vector form $f_{\hat\phi}=\rho_qE_{\hat\phi}+J_zB_{\hat r}-J_{\hat r}B_z$, $f_z=\rho_qE_z+J_{\hat r}B_{\hat\phi}-J_{\hat\phi}B_{\hat r}$ and $f_t=-\mathbf J\cdot\mathbf E$. With $J^r=0$, $E_{\hat\phi}=E_z=0$ and $B_{\hat r}=0$, all three vanish.
\end{proof}
A helical field, $B_{\hat r}=0$, therefore exerts no azimuthal or axial stress on a stationary helical flow, however strong it is, if no axial electric field is applied. If instead the layer is required to carry no net axial current, the convection current of the space charge must be compensated by a conduction current, which requires $E_0\neq0$; the force $\rho_qE_0$ on the space charge then couples the field to the axial motion, at order $v^2/c^2$ (Sec.~\ref{sec:mhdresults}). The coupling requires a radial field component, such as arises in an expanding or diverging jet. The radial field is accordingly the main magnetic parameter below.

\subsection{Imposed-field approximation}
\label{sec:imposed}
In the imposed-field approximation the field is the external field, $B_{\hat r}=b/r$, $B_{\hat\phi}=B_{\phi1}R_1/r$ and $B_z=B_0$, and the field induced by the currents in the layer is neglected. This approximation is exact in the nonrelativistic limit for any magnetic Reynolds number, but it is not the low-conductivity limit of the full problem in the relativistic regime: the difference from the solution with induction is of order $v^2/c^2$ and does not vanish as $\sigma_e\to0$ at fixed Hartmann number (Proposition~\ref{prop:induction}). It is retained as a reference that isolates the effect of induction, and the solution with induction (Sec.~\ref{sec:mhdB}) is the model proper. The current is then given by Eq.~\eqref{ohm}, with $\rho'$ obtained from $\rho_q=\sigma_ee^t+\gamma\rho'$. For $E_0=0$ the force components are (verified symbolically, Appendix~\ref{app:proofs})
\begin{align}
f_\phi&=-\sigma_e\gamma b^2\Omega+\rho_q\,bV,\label{fphiA}\\
f_z&=-\sigma_e\gamma\frac{b^2V}{r^2}-\rho_q\,b\Omega,\label{fzA}\\
\rho_q&=B_{\hat\phi}V'-B_z\frac{(r^2\Omega)'}{r},\label{rhoqA}
\end{align}
and $f_t=0$. The first terms are the conduction (Hartmann) braking of the rotation and of the axial motion, increased by the factor $\gamma$. The second terms are the force on the convected space charge, which is present only if an azimuthal or axial field accompanies the radial one; they do not contain $\sigma_e$. Since $f_t=0$, the fluid energy flux $\KE$ remains constant: the field does no work in the laboratory frame, and the Joule heat is supplied by the mechanical energy of the flow. The angular and axial momentum removed from the fluid is, in this approximation, transferred to the unspecified external sources of the field, because the imposed field does not respond to the currents; the solution with induction accounts for it through the Maxwell stresses [Eq.~\eqref{totalflux}].

For $B_{\phi1}=B_0=0$ the forces depend on $b$ and $\sigma_e$ only through the Hartmann number
\begin{equation}
\mathrm{Ha}^2=\frac{\sigma_eb^2}{\eta},
\end{equation}
in units of $R_1$ and $c$. In the nonrelativistic limit the equations reduce to $(\eta r^3\Omega')'=\sigma_eb^2r(\Omega-\Omega_c)$ and $(\eta rV')'=\sigma_eb^2V/r$, with $\Omega_c=E_0/b$, and have the solutions
\begin{equation}
\begin{aligned}\Omega&=\Omega_c+a_+r^{m_+}+a_-r^{m_-},\quad m_\pm=-1\pm\sqrt{1+\mathrm{Ha}^2},\\ V&=c_+r^{\mathrm{Ha}}+c_-r^{-\mathrm{Ha}},\end{aligned}
\label{hartmannclassical}
\end{equation}
which are the cylindrical counterparts of Hartmann's solutions \cite{Hartmann1937}, replace Eqs.~\eqref{classical}, and serve as the benchmark of the numerical solutions. In the short-circuit case $\Omega_c=0$. For $I_z=0$, $\Omega_c$ is fixed by $\int_{R_1}^{R_2}r(\Omega-\Omega_c)\,\dd r=0$: it is the angular velocity at which the comoving axial electric field vanishes, and the area-weighted mean of $\Omega$.

\section{Magnetized flow II: induction}
\label{sec:mhdB}
\subsection{Induced field}
With induction, $B_{\hat\phi}(r)$ and $B_z(r)$ are determined by Amp\`ere's law, $B_z'=-J^{\hat\phi}$ and $(rB_{\hat\phi})'/r=J^{\hat z}$, with the current~\eqref{ohm}. Because $\rho_q=(rE_{\hat r})'/r$ contains $B_{\hat\phi}'$ and $B_z'$ through Eq.~\eqref{Er}, these are two linear equations for the field derivatives, which are solved explicitly at each radius. The interface conditions are
\begin{equation}
B_{\hat\phi}(R_1)=B_{\phi1},\qquad B_z(R_2)=B_0 ,
\label{magbc}
\end{equation}
that is, the axial current enclosed by the spine-side interface, $2\pi R_1B_{\phi1}$, and the axial field outside the sheath-side interface are prescribed. With Eqs.~\eqref{forcedflux} the system has eight first-order equations and eight conditions. For $I_z=0$, Amp\`ere's law gives the additional condition $R_2B_{\hat\phi}(R_2)=R_1B_{\phi1}$, which determines $E_0$. The electromagnetic stress-energy tensor satisfies $\nabla_\mu T^{\mu}_{{\rm EM}\,\nu}=-F_{\nu\alpha}J^\alpha$, so that the total fluxes are again constant:
\begin{equation}
\begin{aligned}&\KL-b\,rB_{\hat\phi}=\mathrm{const},\quad \KE-E_0\,rB_{\hat\phi}=\mathrm{const},\\ &\KP-bB_z-E_0\,rE_{\hat r}=\mathrm{const}.\end{aligned}
\label{totalflux}
\end{equation}
The angular and axial momentum removed from the fluid by the Lorentz force is carried to the interfaces by the Maxwell stresses $-B_{\hat r}B_{\hat\phi}$ and $-B_{\hat r}B_z-E_{\hat r}E_z$, and the energy by the Poynting flux $-E_0B_{\hat\phi}$. For $I_z=0$ and $B_{\phi1}=0$, $rB_{\hat\phi}$ vanishes at both interfaces, in agreement with Proposition~\ref{prop:torque}.

\begin{proposition}[Induction feedback]\label{prop:induction}
(i) In the nonrelativistic limit the imposed-field solution is exact for any magnetic Reynolds number: the induced field does not change the force. (ii) For $B_{\phi1}=B_0=0$, the solution with induction depends on $b$ and $\sigma_e$ only through $\mathrm{Ha}$, for either circuit condition, and the induced field is proportional to $\sigma_e^{1/2}$ at fixed $\mathrm{Ha}$. (iii) The difference between the two approximations is therefore a relativistic effect, of relative order $v^2/c^2$, which for $B_{\phi1}=B_0=0$ is independent of $\sigma_e$ at fixed $\mathrm{Ha}$. A limit $\sigma_e\to0$ at fixed $\mathrm{Ha}$ requires $b\propto\sigma_e^{-1/2}\to\infty$.
\end{proposition}
\begin{proof}
(i) Nonrelativistically, $J_{\hat\phi}=\sigma_e(\mathbf v\times\mathbf B)_{\hat\phi}=\sigma_eVB_{\hat r}$ and $J_z=\sigma_e(E_0-r\Omega B_{\hat r})$, since $v_r=0$; neither contains $B_{\hat\phi}$ or $B_z$, and the space-charge terms are of higher order in $v/c$. (ii) The substitution $b=\mathrm{Ha}\,\sigma_e^{-1/2}$, $E_0\propto\sigma_e^{-1/2}$, $(B_{\hat\phi},B_z,E_{\hat r},\rho_q,J)\propto\sigma_e^{1/2}$ leaves Eqs.~\eqref{ohm}, \eqref{Er}, Amp\`ere's law, Eqs.~\eqref{forcedflux} and the homogeneous conditions~\eqref{magbc}, and the condition $I_z=0$, invariant. (iii) follows from (i) and (ii).
\end{proof}
In a relativistic flow the induced field enters through the radial electric field~\eqref{Er}, and hence through the space charge and its convection current. The same mechanism produces an induced field even when there is no coupling: for $b=0$, the convected space charge modifies $B_z$ and $B_{\hat\phi}$ at order $v^2$ (Sec.~\ref{sec:mhdresults}), although by Proposition~\ref{prop:nob} it does not modify the flow.

\subsection{Results}
\label{sec:mhdresults}
The fiducial interface velocities and thermal conditions of Sec.~\ref{sec:results} are retained, with $\lambda=1$ and $\sigma_e=1$ in units of $c/R_1$, and with zero net axial current unless stated. For $I_z=0$, $E_0$ is an unknown parameter of the boundary-value problem. The checks are listed in Table~\ref{tab:mhdverification}. Both approximations reproduce the hydrodynamic fluxes for $b=E_0=0$ to $4\times10^{-16}$; the imposed-field solution approaches Eq.~\eqref{hartmannclassical} with relative corrections $0.542\epsilon^2$ in $\KL$ and $0.633\epsilon^2$ in $\KP$ (at $\mathrm{Ha}=1.5$); Eqs.~\eqref{torque} hold to $2\times10^{-16}$; the total fluxes~\eqref{totalflux} are constant to $4\times10^{-14}$; and the energy balance including Joule heating is satisfied to $2\times10^{-6}$, the accuracy of the quadrature.

\begin{figure*}
\includegraphics[width=\textwidth]{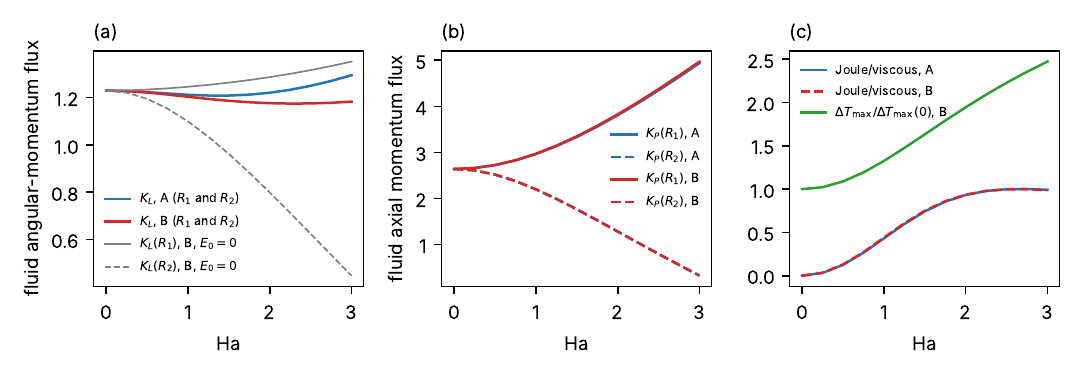}
\caption{Radial field, fiducial velocities, $\sigma_e=1$, $\lambda=1$, equal interface temperatures, as functions of $\mathrm{Ha}$. (a) Fluid angular-momentum flux, equal at both interfaces for zero net axial current, for the imposed-field approximation (A) and with induction (B); grey: with induction and $E_0=0$ at the spine-side (solid) and sheath-side (dashed) interfaces. (b) Fluid axial momentum flux at the spine-side ($R_1$, solid) and sheath-side ($R_2$, dashed) interfaces, zero net current. (c) Ratio of integrated Joule to viscous heating, and maximum temperature excess with induction relative to $\mathrm{Ha}=0$.}
\label{fig:mhdscan}
\end{figure*}

\begin{table*}[t]
\caption{Fluid fluxes at the two interfaces for a radial field (fiducial velocities, $\sigma_e=1$). A: imposed field; B: with induction; both with zero net axial current, for which $\KL(R_1)=\KL(R_2)$. S: with induction and $E_0=0$ (short circuit). $\mathcal D_J$ and $\mathcal D$ are the integrated rest-frame Joule and viscous heating.}
\label{tab:mhd}
\begin{ruledtabular}
\begin{tabular}{lccccccc}
 & $\KL(R_1)$ & $\KL(R_2)$ & $\KP(R_1)$ & $\KP(R_2)$ & $E_0$ & $\mathcal D_J/\mathcal D$ & $\Delta T_{\max}$\\
\midrule
Ha$=0$ & 1.230 & 1.230 & 2.639 & 2.639 & 0 & 0 & 0.209\\
1, A & 1.212 & 1.212 & 2.962 & 2.201 & 0.185 & 0.431 & 0.275\\
1, B & 1.204 & 1.204 & 2.970 & 2.196 & 0.094 & 0.439 & 0.277\\
1, S & 1.246 & 1.100 & 2.966 & 2.174 & 0 & 0.456 & 0.280\\
2, A & 1.220 & 1.220 & 3.805 & 1.284 & 0.306 & 0.933 & 0.404\\
2, B & 1.176 & 1.176 & 3.826 & 1.278 & 0.180 & 0.936 & 0.407\\
2, S & 1.286 & 0.800 & 3.826 & 1.232 & 0 & 0.945 & 0.414\\
3, A & 1.294 & 1.294 & 4.938 & 0.325 & 0.389 & 0.993 & 0.514\\
3, B & 1.183 & 1.183 & 4.971 & 0.320 & 0.258 & 0.990 & 0.517\\
3, S & 1.352 & 0.448 & 4.985 & 0.267 & 0 & 0.983 & 0.526\\
\end{tabular}
\end{ruledtabular}
\end{table*}

\begin{figure}
\includegraphics[width=\columnwidth]{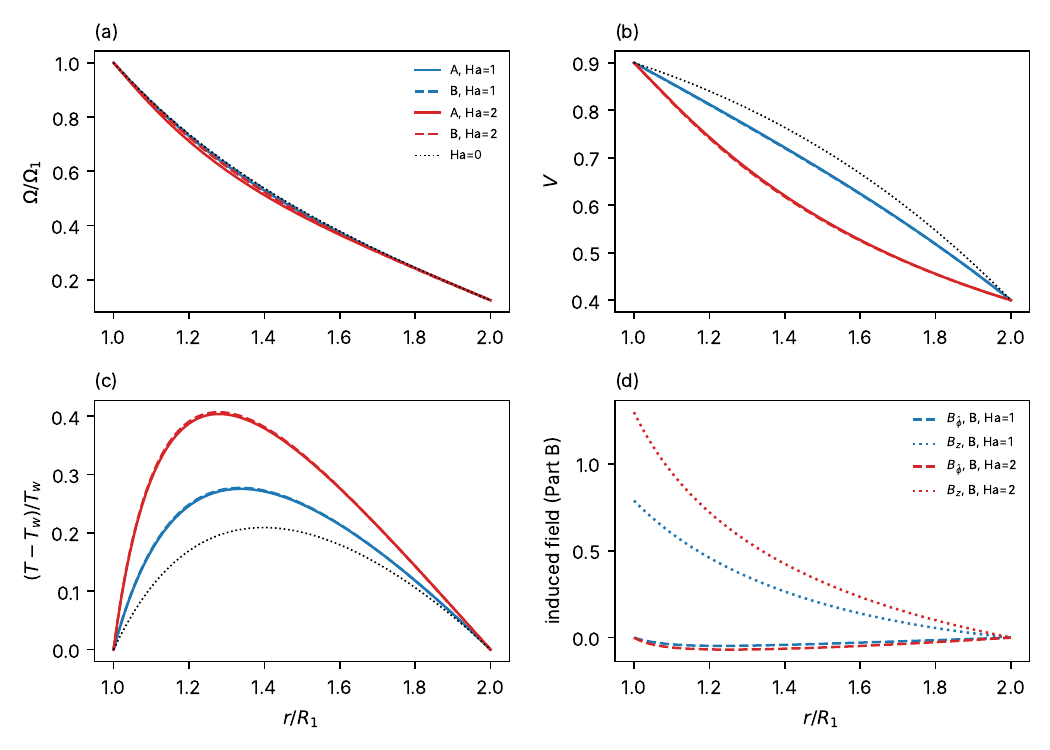}
\caption{Profiles for a radial field with $\mathrm{Ha}=1$ and $2$ and zero net axial current, imposed-field approximation (A, solid) and with induction (B, dashed); dotted black: $\mathrm{Ha}=0$. (a) Angular velocity, (b) axial velocity, (c) temperature excess, (d) induced $B_{\hat\phi}$ (dashed) and $B_z$ (dotted), Part B.}
\label{fig:mhdprofiles}
\end{figure}

Figure~\ref{fig:mhdscan} and Table~\ref{tab:mhd} summarize the effect of a radial field. The axial motion is braked throughout the layer, so that the fluid axial momentum flux decreases from the spine-side to the sheath-side interface; for $\mathrm{Ha}=2$ it falls from $3.83$ to $1.28$ with induction, and the difference is transmitted by the Maxwell stress $-B_{\hat r}B_z-E_{\hat r}E_0$. The flux delivered to the spine-side interface increases at the same time, since the braked profile is steeper there [Fig.~\ref{fig:mhdprofiles}(b)]. The rotation behaves differently. With zero net axial current the angular-momentum flux is the same at both interfaces (Proposition~\ref{prop:torque}) and changes little with $\mathrm{Ha}$: with induction it is $1.204$, $1.176$ and $1.183$ for $\mathrm{Ha}=1$, $2$ and $3$, compared with $1.230$ without a field. The axial electric field adjusts so that the fluid inside $r\approx1.49R_1$ rotates faster than $\Omega_c=E_0/b$ and is braked, while the fluid outside rotates more slowly and is accelerated (for $\mathrm{Ha}=2$, $\Omega_c=0.090$); the angular-velocity profile is flattened [Fig.~\ref{fig:mhdprofiles}(a)]. In the short-circuit case, by contrast, the field exerts a net torque, and the angular-momentum flux falls from $1.29$ at the spine side to $0.80$ at the sheath side for $\mathrm{Ha}=2$. Joule heating becomes comparable to the viscous heating at $\mathrm{Ha}\approx2$, and the maximum temperature excess increases from $0.21T_w$ to $0.41T_w$; the temperature maximum moves towards the spine side, where the shear and the Joule heating are largest.

Induction changes the axial momentum flux by at most $1.5\%$ in this range, but it lowers the angular-momentum flux by $3.6\%$ at $\mathrm{Ha}=2$ and $8.6\%$ at $\mathrm{Ha}=3$ relative to the imposed-field approximation, and it lowers $E_0$ by $34$--$49\%$. In the short-circuit case the differences are larger, $13\%$ at the spine side and $25\%$ at the sheath side for $\mathrm{Ha}=3$. In the nonrelativistic limit the relative differences for $I_z=0$ are $-0.044\epsilon^2$ in $\KL$ and $+0.0039\epsilon^2$ in $\KP$ (at $\mathrm{Ha}=1.5$), with $\epsilon=V_1$ and all velocities scaled together, in agreement with Proposition~\ref{prop:induction}. For $\mathrm{Ha}=2$ ($b=2$) the induced axial field at the spine side is $B_z=1.30$, that is, $0.65B_{\hat r}(R_1)$ [Fig.~\ref{fig:mhdprofiles}(d)] ; it is generated by the azimuthal conduction current $\sigma_e\gamma VB_{\hat r}$ of the axially moving fluid.

When an axial field $B_0$ accompanies the radial one, the space-charge terms in Eqs.~\eqref{fphiA} and \eqref{fzA} depend on $\sigma_e$ separately from $\mathrm{Ha}$. For $\mathrm{Ha}=1$ and $B_0=2$, the angular-momentum flux is $1.235$ for $\sigma_e=1$ and $1.269$ for $\sigma_e=0.1$ in the imposed-field approximation, compared with $1.212$ for $B_0=0$; with induction the values are $1.270$ and $1.348$, compared with $1.204$. The axial field thus increases the angular-momentum flux, and more so at lower conductivity. The increase arises from the force on the convected space charge together with the readjustment of $E_0$ required by the zero-current condition; the two contributions have not been separated. Finally, for $b=0$, $B_0=1$ and $B_{\phi1}=0.5$ with $E_0=0$, the flow is unchanged, as required by Proposition~\ref{prop:nob}, while the induced axial field decreases to $0.958B_0$ at the spine side and $rB_{\hat\phi}$ decreases from $0.50$ at the spine side to $0.28$ at the sheath side, because of the convection current of the space charge. If the same layer is required to carry no net axial current, an axial field $E_0=0.13$ is needed to cancel that convection current, and the force on the space charge changes $\KP$ by up to $0.6\%$ and $\KL$ by $0.15\%$.

These results depend on assumptions that are stronger than those of the hydrodynamic part. The conductivity is scalar, and the Hall effect and the anisotropy of viscosity and conduction with respect to the field are neglected. This is the limit of unmagnetized transport, in which the product of the gyrofrequency and the collision time is small for the particles that carry momentum and heat; a field strong enough to brake the flow appreciably may violate this condition in a jet plasma (Sec.~\ref{sec:scope}). The space charge must also be small compared with the charge density $e_cn$ of either species, where $e_c$ is the elementary charge and $n$ the number density of either species, the condition for the quasi-neutral one-fluid description used here. The parameter range is also restricted. In dimensional form, $\mathrm{Ha}=B_{\hat r}(R_1)R_1(\sigma_e/\eta)^{1/2}/c$ in Heaviside--Lorentz or Gaussian units [$B_{\hat r}(R_1)R_1(\sigma_e/\eta)^{1/2}$ in SI units], and the choice $\sigma_e=1$ in units of $c/R_1$ corresponds to a magnetic Reynolds number $\mathrm{Rm}=\sigma_evR_1/c^2$ of order $v/c\lesssim1$. In astrophysical jets $\mathrm{Rm}\gg1$. At fixed $\mathrm{Ha}$ the induced field relative to $b$ grows in proportion to $\sigma_e$ [Proposition~\ref{prop:induction}(ii)]; at $\mathrm{Ha}=2$ the induced axial field at the spine-side interface is already $0.65B_{\hat r}(R_1)$. For $\mathrm{Rm}\gg1$ the induced $B_{\hat\phi}$ and $B_z$ would dominate the field, and their magnetic pressure would enter the radial balance, which is not evaluated here. The regime $\mathrm{Ha}\gg1$, in which the velocity varies in Hartmann layers of thickness $\sim R_1/\mathrm{Ha}$ at the interfaces, has not been explored. The enthalpy $e+P$ does not enter the flux equations and has not been specified, so that the magnetization $B^2/(e+P)$ and the radial balance including $f_r$ are not determined here. Finally, the radial field is introduced as the local form of a diverging field and is not obtained from a jet model. The magnetic results therefore indicate the form and the relative size of the coupling.

\section{Implications and scope}
\label{sec:scope}
\subsection{Possible implications for jet shear layers}
If its assumptions apply, the model has the following implications for spine--sheath layers. First, rotational and longitudinal transport are not independent once either motion is relativistic. Most of the change in the momentum fluxes is kinematic, the time dilation of the laboratory-frame motion by the total Lorentz factor. The dissipated power is coupled in addition through the mixed term in $\Phi$, and in the fiducial case it exceeds the sum of the separate values by about a third. Second, only the relative motion of the interfaces dissipates energy; a common axial velocity changes the laboratory-frame quantities only kinematically. Estimates of shear heating based on laboratory-frame velocity differences can therefore be misleading unless they are formulated in terms of invariant quantities, such as the rapidity difference in Eq.~\eqref{Tmax}. Third, the stationary dissipative layer requires both a heat sink at its interfaces and an external maintenance of the interface velocities; it cannot extend to the jet axis (Proposition~\ref{prop:axis}).

The model also has several limitations. The interfaces are prescribed surfaces of given velocity and temperature, whose conditions in a jet must be supplied by the spine and the sheath. The transport is first-order and isotropic, the coefficients are constant, and radiative losses, axial evolution, and the expansion of the jet are omitted. The first-order Eckart theory is acausal and unstable for general perturbations \cite{HiscockLindblom1985}; in a causal second-order theory \cite{IsraelStewart1979} the dissipative fluxes obey relaxation equations. In the planar problem the relaxation terms vanish identically for the stationary flow, so that the Israel--Stewart solution coincides with the Eckart solution [Ref.~\cite{Gavassino2026}, Sec.~II C]. In rotating flow they do not vanish: the derivative of the radial heat flux along the flow, $U^\mu\nabla_\mu q^\alpha$, has the azimuthal component $\gamma\Omega q/r$, and the shear stress is rotated in the same way. These terms produce an azimuthal heat flux and corrections to the shear stress of relative order $\gamma\Omega\tau$, where $\tau$ is a relaxation time. In kinetic theory the relaxation times are a few times $\eta/(e+P)$, so that the corrections are of relative order $\gamma v_\phi\,\eta/[(e+P)R_1]$. This is the small parameter of the continuum description itself: the inverse Reynolds number $\eta|\sigma|/(e+P)$, with $|\sigma|=(\sigma_{\mu\nu}\sigma^{\mu\nu})^{1/2}=(\Phi/2\eta)^{1/2}$, must be small. In the fiducial case $\max R_1|\sigma|=1.56$, so that $\eta/[(e+P)R_1]\ll0.6$ is required, a condition that in a weakly collisional jet plasma is not assured. Near the limiting speed of Fig.~\ref{fig:map} ($R_1\Omega_1=0.6$, $V_1=0.78$, $\gamma_1=5.6$), $R_1|\sigma|$ reaches $11.7$ and, for $\lambda=1$, the maximum temperature excess is $3.4T_w$; with constant coefficients the model is not reliable there, and that part of the map indicates trends only. Within these limits the base flow is unchanged at leading order, but its stability must be studied in a causal theory. For these reasons the results describe an idealized dissipative shear layer and are not predictions for a particular jet.

\subsection{Anisotropic transport and stability}
In the magnetized part the transport coefficients were taken to be isotropic. In a weakly collisional plasma, however, conduction and viscosity are anisotropic with respect to the field \cite{Chandra2015}. For a purely helical field and radial thermodynamic gradients, the field-aligned heat flux $\propto n^\mu n^\nu(\nabla_\nu T+Ta_\nu)$, with $n^\mu$ the unit vector along the field, vanishes identically, since $n^r=0$. Radial heat removal would then rely on cross-field transport, turbulence or radiation, and the conductivity-independent solutions of Proposition~\ref{prop:kappa} would no longer apply in the form given here. An anisotropic treatment, and the linear stability of the dissipative base flow with respect to centrifugal, Kelvin--Helmholtz and current-driven modes \cite{GourgouliatosKomissarov2018,Bodo2019,Vlahakis2023}, are left for subsequent work.

\section{Conclusions}
The special-relativistic Taylor--Couette problem with radial heat conduction has been extended to helical flow. The three Killing fluxes reduce the problem to two velocity equations with a linear Lorentz factor and a temperature equation, with the heat flux given algebraically by the three fluxes. The viscous heating is positive definite but not additive in the two shear rates, and zero heat flux is incompatible with any shear. For axial shear with equal interface temperatures the solution is obtained in closed form; it is independent of the conductivity, and its maximum temperature excess depends only on the rapidity difference. A regular source-free solution through the axis must be rigid. The numerical solutions reproduce the published purely rotating benchmark and show that axial relativistic motion can increase the angular-momentum transport by a factor of order unity or more, mainly through the total Lorentz factor. With an external magnetic field and a vanishing axial electric field, only its radial component couples to the azimuthal and axial motion; the coupling consists of a conduction braking increased by $\gamma$ and of a force on the convected space charge. The net torque on the layer is proportional to the net axial current, so that for a layer without net current the field redistributes angular momentum instead of removing it, while the axial motion is braked in either case. Induction leaves the nonrelativistic solution unchanged but modifies the relativistic one at order $v^2/c^2$, independently of the conductivity at fixed Hartmann number, and the total Killing fluxes then include the Maxwell stresses. These conclusions depend on the first-order isotropic transport, the constant coefficients and the prescribed interfaces of the model.

\begin{acknowledgments}
The author thanks Prof.~Andria Rogava for guidance and consultation during the development of this work, and Ilia State University, where this research was conducted during the author's employment as a research assistant.
\end{acknowledgments}

\section*{Data availability}
The scripts that produce all figures and tables, the computed data and the symbolic checks are provided as ancillary files with the arXiv version of this article.

\appendix
\section{Verification of the numerical solutions}
\label{app:verification}
Table~\ref{tab:verification} lists the checks of the hydrodynamic solutions and Table~\ref{tab:mhdverification} those of the magnetized solutions. In Table~\ref{tab:verification} each deviation is the largest absolute or relative difference over a uniform grid of 4001 points.

\begin{table}[!htbp]
\caption{Numerical checks.}
\label{tab:verification}
\begin{ruledtabular}
\begin{tabular}{lc}
Check & Largest deviation\\
\midrule
Ref.~\cite{Paper1}, Table V (relative) & $6.4\times10^{-10}$\\
Exact axial: $V(r)$, $T(r)$ & $4.4\times10^{-15}$\\
Exact axial: $\KE,\KP$ (relative) & $8.4\times10^{-16}$\\
Eq.~\eqref{Tmax} & $7.0\times10^{-10}$\\
Axial: $\KP$, $\lambda=1$ vs $0.05$ (rel.) & $4.1\times10^{-16}$\\
Boost $0.8$: $\Omega-\Omega_0/\gamma_\beta$, $T-T_0$ & $5.6\times10^{-15}$\\
Boost: fluxes (relative) & $6.2\times10^{-14}$\\
Rigid motion, $T\propto\gamma$: $|K|$ & $1.2\times10^{-15}$\\
SR-H: energy balance (rel.)\footnotemark[1] & $3.6\times10^{-8}$\\
SR-H: Eckart law (relative) & $2.7\times10^{-11}$\\
SR-H: tol.\ $10^{-7}$ vs $10^{-11}$ (rel.) & $1.3\times10^{-10}$\\
\end{tabular}
\end{ruledtabular}
\footnotetext[1]{Limited by the trapezoidal quadrature.}
\end{table}

\begin{table}[!htbp]
\caption{Checks of the magnetized solutions. Zero net axial current except in the first row; the energy-balance and total-flux rows also include $E_0=0$. The $\epsilon^2$ coefficients are compared between $\epsilon=0.02$ and $0.01$.}
\label{tab:mhdverification}
\begin{ruledtabular}
\begin{tabular}{lc}
Check & Largest deviation\\
\midrule
$b=E_0=0$: A, B vs hydrodynamic & $4.1\times10^{-16}$\\
A vs Eq.~\eqref{hartmannclassical}: $\epsilon^2$ coefficient & $1.4\times10^{-4}$\\
B vs A, $\epsilon\to0$: $\epsilon^2$ coefficient & $1.0\times10^{-6}$\\
A: $\sigma_e$ dependence at fixed Ha & $0$\\
B: $\sigma_e$ dependence at fixed Ha & $2.3\times10^{-14}$\\
A: energy balance with Joule heating & $1.7\times10^{-6}$\\
B: energy balance with Joule heating & $1.9\times10^{-6}$\\
$I_z=0$: Eqs.~\eqref{torque}, A and B & $2.2\times10^{-16}$\\
B: total fluxes, Eq.~\eqref{totalflux} & $2.3\times10^{-14}$\\
B with $B_0$: total fluxes & $4.0\times10^{-14}$\\
\end{tabular}
\end{ruledtabular}
\end{table}

\section{Derivations}
\label{app:proofs}
All identities of Secs.~\ref{sec:kinematics} and \ref{sec:conservation} were also obtained independently by computer algebra. Starting from the metric, $\Gamma^\mu{}_{\nu\lambda}$, $\nabla_\mu U^\nu$, $a^\mu$, $\sigma^{\mu\nu}$ and $T^{\mu\nu}$ were constructed, and the following were checked in both the cylindrical and the planar geometry: the normalization of $U^\mu$; $\theta=0$; Eq.~\eqref{acc}; $\sigma^{rr}=0$, $\sigma^\mu{}_\mu=0$ and $\sigma^{\mu\nu}U_\nu=0$; the reduction of the three Killing components of $\nabla_\mu T^{\mu}{}_\nu$ to $(rT^r{}_\nu)'/r$; the solution of Eqs.~\eqref{fluxes} for $\Omega'$, $V'$ and $q$, Eqs.~\eqref{q}--\eqref{V}; both forms of Eq.~\eqref{Phi}; the comoving energy equation; Eq.~\eqref{Qprime}; Eq.~\eqref{pressure}; Eq.~\eqref{eckart}; the Newtonian limits; the vanishing of $\sigma^{\mu\nu}$ for rigid helical motion; the boost relations of Sec.~\ref{sec:boost}; and the exact solution, Eqs.~\eqref{axialexact}--\eqref{Tmax}. The boost relations and the exact solution contain square roots whose branches prevented a complete symbolic simplification; they were therefore evaluated at random states, where they hold to $10^{-12}$.

The nonzero Christoffel symbols are $\Gamma^r_{\phi\phi}=-r$ and $\Gamma^\phi_{r\phi}=\Gamma^\phi_{\phi r}=1/r$. The radial components of the shear tensor obtained from the computer-algebra construction are Eqs.~\eqref{srt}--\eqref{srz}. The reduction to Eqs.~\eqref{omega} and \eqref{V} then follows by hand. By Eqs.~\eqref{fluxes2}, the combinations $r^2\Omega\KE-\KL$ and $V\KE-\KP$ do not contain $q$:
\begin{align*}
r^2\Omega\KE-\KL&=2\eta r^3\left(\sigma^{r\phi}-\Omega\sigma^{rt}\right),\\
V\KE-\KP&=2\eta r\left(\sigma^{rz}-V\sigma^{rt}\right).
\end{align*}
With Eqs.~\eqref{srt}--\eqref{srz}, $\sigma^{r\phi}-\Omega\sigma^{rt}=\tfrac12\gamma^3\Omega'(1-V^2-v_\phi^2)=\tfrac12\gamma\Omega'$ and $\sigma^{rz}-V\sigma^{rt}=\tfrac12\gamma^3V'(1-v_\phi^2-V^2)=\tfrac12\gamma V'$, which are Eqs.~\eqref{omega} and \eqref{V}. The mixed terms cancel exactly, and the factor $\gamma^{-2}$ that remains reduces the cubic Lorentz factor of the shear tensor to a linear one. This is the same mechanism as in Ref.~\cite{Paper1}, now acting on both components.

The electromagnetic terms of Secs.~\ref{sec:mhdA} and \ref{sec:mhdB} were derived in the same way. With $F_{\mu\nu}$ built from Eq.~\eqref{fieldsym} and Eq.~\eqref{Er} obtained from $e^r=0$, the current $J^\mu=\nabla_\nu F^{\mu\nu}$, the Ohm-law conditions for $B_{\hat\phi}'$ and $B_z'$, the forces of both approximations and $T^{\mu\nu}_{\rm EM}$ were computed, and the following were checked: $J^r\equiv0$; $e^\mu U_\mu=0$; that the time component of Ohm's law is implied by the other two; $(rT^{r}_{{\rm EM}\,\nu})'/r=-F_{\nu\alpha}J^\alpha$ for the three Killing directions; $-U^\nu f_\nu=\sigma_ee_\mu e^\mu$ in both approximations; $f_t=f_\phi=f_z=0$ for $b=E_0=0$ (Proposition~\ref{prop:nob}); and the nonrelativistic limits of Eqs.~\eqref{fphiA} and \eqref{fzA}. The numerical solutions use the same symbolic expressions for the electromagnetic terms.

\bibliographystyle{apsrev4-2}
\bibliography{references}
\end{document}